\documentclass[conference]{IEEEtran}
\IEEEoverridecommandlockouts

\usepackage{cite}
\usepackage{amsmath,amssymb,amsfonts}
\usepackage{graphicx}
\usepackage{textcomp}
\usepackage{xcolor}
\usepackage{array}
\usepackage{url}
\usepackage{multirow}
\usepackage{booktabs}
\usepackage{makecell}
\usepackage{float}
\usepackage{bbm}
\usepackage{tikz}
\usetikzlibrary{arrows.meta,positioning}
\usepackage[caption=false,font=footnotesize]{subfig}
\usepackage[normalem]{ulem}
\usepackage{booktabs}
\usepackage{algorithm}
\usepackage{algpseudocode}
\usepackage{amssymb}   
\usepackage{pifont}   
\algrenewcommand\algorithmicrequire{\textbf{Input:}}

\usepackage[all=normal,paragraphs=tight,floats=tight,mathspacing=tight,wordspacing=tight,charwidths=normal,mathdisplays=tight,leading=tight,leadingfraction=1.005,wordspacingfraction=0.95]{savetrees}

\def\BibTeX{{\rm B\kern-.05em{\sc i\kern-.025em b}\kern-.08em
    T\kern-.1667em\lower.7ex\hbox{E}\kern-.125emX}}

\begin{document}

\title{Model-based feedforward architecture for efficient, interpretable and versatile channel charting}

\author{
    \IEEEauthorblockN{
        Yara Kafa, Steve Sawadogo, Vincent Savaux, Matthieu Crussière, Joumana Farah, Luc Le Magoarou
    }
    \IEEEauthorblockA{
        Univ Rennes, INSA Rennes, CNRS, IETR-UMR 6164, Rennes, France
    }
}

\maketitle

\begin{abstract}
Channel charting is an unsupervised dimensionality reduction technique that maps wireless channel observations to a low-dimensional representation while preserving spatial neighborhood relationships. The process typically involves two sequential steps: first, computing a spatially consistent distance metric, and second, training a feedforward neural network to preserve these distances. While classical architectures such as multilayer perceptrons (MLPs) are commonly employed for the second step, we propose an alternative model-based two-layer architecture. This architecture operates by computing correlations in channel space, followed by thresholding and interpolation in chart space. The proposed approach offers three key advantages over classical architectures: reduced computational complexity, enhanced interpretability, and greater versatility. These benefits are demonstrated and benchmarked against state-of-the-art architectures on a realistic dataset.
\end{abstract}


\section{Introduction}

Channel state information (CSI) contains valuable
information about the radio environment and the
spatial relationships between users. By exploiting
this information, channel charting (CC) enables
high-dimensional channel observations to be mapped
into a low-dimensional representation that preserves
spatial neighborhood relationships without requiring
ground-truth user positions \cite{8444621}.
Initially introduced for single-base-station scenarios,
CC has been extended to multipoint wireless systems
\cite{8645281} and to the construction of charts
aligned with real-world coordinates \cite{10437714}.
Beyond providing compact representations of the radio
environment, CC has demonstrated its potential in
various wireless communication applications,
including low-overhead centralized precoding
\cite{11443835}, energy-efficient antenna activation
\cite{kafa:hal-05861842}, spatially robust jamming
suppression \cite{Sawadogo2026Jamming}, and
low-complexity resource allocation
\cite{abbass2026channel} in both conventional
and cell-free massive MIMO systems.

Typically, CC is constructed from a dataset
of CSI observations by computing pairwise channel
dissimilarities using spatially consistent measures
\cite{10495336}. The resulting dissimilarity matrix
is then processed using dimensionality reduction
techniques, such as multidimensional scaling (MDS)
\cite{repec:spr:psycho:v:29:y:1964:i:1:p:1-27}
and ISOMAP \cite{tenenbaum_global_2000}, to obtain
a low-dimensional channel chart. However, these
methods do not inherently provide an explicit
mapping for previously unseen channel observations.
To enable feedforward chart generation, multilayer
perceptron (MLP)-based encoders have therefore been
widely investigated \cite{8919897,9448128},
learning a direct mapping from channel observations
to their corresponding low-dimensional embeddings.

Despite their flexibility, MLP-based encoders present
several limitations. Their charting performance and
computational complexity depend strongly on the
network architecture, particularly the number and
size of fully connected layers. Furthermore, their
learned transformations are not explicitly derived
from wireless channel properties, limiting the
interpretability of the resulting mapping. These
encoders are also generally designed for a specific
channel representation, potentially requiring
retraining or architectural adaptation when the
input representation changes. These limitations
motivate the following question:
\emph{Can feedforward channel charting achieve
higher embedding quality with lower computational
complexity? Can it also retain physically
interpretable operations and support different
channel representations without retraining?}

To address these questions, we investigate an existing
model-based two-layer feedforward encoder that
incorporates wireless channel knowledge through
physically meaningful operations. Unlike conventional
MLP-based architectures, this approach provides an
interpretable mapping whose parameters can be reused
across different channel representations by adapting
the feedforward processing. We evaluate its channel
charting quality and computational efficiency against
MLP-based encoders and investigate its versatility
when instantaneous CSI is replaced by statistical
channel observations in the form of empirical
covariance matrices.

The \textbf{main contributions} of this work are
summarized as follows:

\begin{itemize}
    \item \textbf{Performance and computational efficiency:}
    We demonstrate that the model-based encoder
    achieves superior channel charting quality
    with fewer trainable parameters than
    conventional MLP-based architectures.
    Furthermore, we benchmark its performance
    against the published Multi-cell Outdoor
    Channel State Information Dataset (MOCSID)
    results \cite{11037113}, using the same
    training and testing trajectories, achieving
    improved trustworthiness and Kruskal stress
    while maintaining competitive continuity.

    \item \textbf{Versatility across channel representations:}
    We demonstrate the versatility of the
    model-based encoder by adapting its feedforward
    operations to different channel representations,
    while reusing the same encoder parameters
    without retraining. This enables the placement
    of non-cooperating user equipments (UEs),
    such as jammers, in the channel chart without
    requiring their instantaneous CSI.
    
\end{itemize}

The proposed framework is evaluated using the
realistic MOCSID dataset \cite{11037113}.
The results highlight the potential of model-based
feedforward channel charting to provide efficient,
interpretable, and versatile channel representations
for diverse wireless communication applications.

\section{System Model}

We consider a multipoint wireless system comprising $L$
base stations (BSs), each equipped with $N$ antennas,
and operating over $S$ subcarriers. For a legitimate
user $u$, let $\mathbf h_{u,\ell,s}\in\mathbb C^N$
denote the channel vector between user $u$ and
BS $\ell$ at subcarrier $s$.
The global channel observation
$\mathbf h_u\in\mathbb C^{LNS}$ is obtained by
concatenating the channel vectors across all BSs,
antennas, and subcarriers.

We also consider a scenario involving $K_e$
single-antenna malicious users, referred to as
jammers, simultaneously transmitting independent
unit-power symbols over the $S$ subcarriers.
All jammers are assumed to transmit
with the same total power $P_e$, uniformly distributed
across the $S$ subcarriers.
Unlike legitimate users, the instantaneous CSI
of the jammers is assumed unavailable at the BSs.
The received \textit{interference signal} at snapshot $t$
and subcarrier $s$ is modeled as
\begin{equation}
    \mathbf y_{s,t}
    =
    \sum_{k=1}^{K_e}
    \sqrt{\frac{P_e}{S}}\,
    \mathbf h_{k,s} x_{k,s,t}
    +\mathbf n_{s,t},
\end{equation}
where $\mathbf h_{k,s}\in\mathbb C^{LN}$
denotes the global channel vector of jammer $k$
at subcarrier $s$, and $x_{k,s,t}$ denotes the
independent unit-power symbol transmitted by
jammer $k$ at snapshot $t$ and subcarrier $s$.
The noise vector follows
$\mathbf n_{s,t}\sim
\mathcal{CN}(\mathbf 0,\sigma^2\mathbf I_{LN})$.

Although instantaneous jammer CSI is unavailable,
the theoretical spatial covariance matrix of the
received interference is given by
\begin{equation}
    \mathbf R_{e,s}
    =
    \mathbb E[
    \mathbf y_{s,t}\mathbf y_{s,t}^H]
    =
    \frac{P_e}{S}
    \sum_{k=1}^{K_e}
    \mathbf h_{k,s}\mathbf h_{k,s}^H
    +\sigma^2\mathbf I_{LN}.
\end{equation}
This covariance corresponds to an ensemble
average over infinitely many observations.
In practice, it is approximated using a finite
number of snapshots, as detailed in
Section~\ref{sec:versatility}.

\section{Model-Based Feedforward Channel Charting}

To enable the mapping of previously unseen channel
observations into the low-dimensional chart space,
we consider a feedforward encoder
$\mathcal E_{\boldsymbol\theta}$, parameterized
by $\boldsymbol\theta$, such that
\begin{equation}
    \mathbf z_u =
    \mathcal E_{\boldsymbol\theta}(\mathbf h_u),
\end{equation}
where $\mathbf h_u\in\mathbb C^{LNS}$
and $\mathbf z_u\in\mathbb R^d$, with $d\ll LNS$.
The encoder is trained without ground-truth
user positions to preserve spatial neighborhood
relationships, such that physically nearby users
$u$ and $v$ located at
$\mathbf p_u,\mathbf p_v\in\mathbb R^2$,
respectively, with
$\|\mathbf p_u-\mathbf p_v\|_2$ small,
are mapped to nearby chart coordinates, with
$\|\mathbf z_u-\mathbf z_v\|_2$ small.

\subsection{ISOMAP-Based Initialization}

We consider a set of $N_c$ calibration channel observations
$\{\mathbf h_i\}_{i=1}^{N_c}$, collected without knowledge
of the corresponding user positions.
To characterize their spatial relationships, we employ
the phase-insensitive channel distance proposed in
\cite{9526758}:
\begin{equation}
    \delta(i,j)=
    \sqrt{2-2\frac{|\mathbf h_i^H\mathbf h_j|}
    {\|\mathbf h_i\|_2\|\mathbf h_j\|_2}}.
\end{equation}

These distances are used to construct a
$k_{\mathrm{NN}}$-nearest-neighbor graph, whose nodes
represent calibration observations and edges connect
neighboring samples, weighted by their channel
dissimilarities. Geodesic distances are then approximated
by shortest paths along the graph \cite{10495336}.
ISOMAP \cite{tenenbaum_global_2000} is subsequently
applied to the geodesic distance matrix to obtain
low-dimensional embeddings
$\mathbf z_i\in\mathbb R^d$, collected into
\begin{equation}
    \mathbf Z =
    [\mathbf z_1^T;\ldots;\mathbf z_{N_c}^T]
    \in\mathbb R^{N_c\times d}.
\end{equation}

The corresponding normalized calibration channels
are collected into
\begin{equation}
    \mathbf D =
    [\check{\mathbf h}_1,\ldots,
    \check{\mathbf h}_{N_c}]
    \in\mathbb C^{LNS\times N_c},
\end{equation}
where $\check{\mathbf h}_i =
\mathbf h_i/\|\mathbf h_i\|_2$.
Each column $\mathbf d_i=\check{\mathbf h}_i$
of $\mathbf D$ represents a dictionary atom
associated with calibration point $i$.

Together, $\mathbf D$ and $\mathbf Z$ constitute
the initial encoder parameters
$\boldsymbol\theta=\{\mathbf D,\mathbf Z\}$.

\subsection{Model-Based Encoder and Triplet-Based Training}

\begin{figure}[t]
    \centering
    \includegraphics[width=\columnwidth]{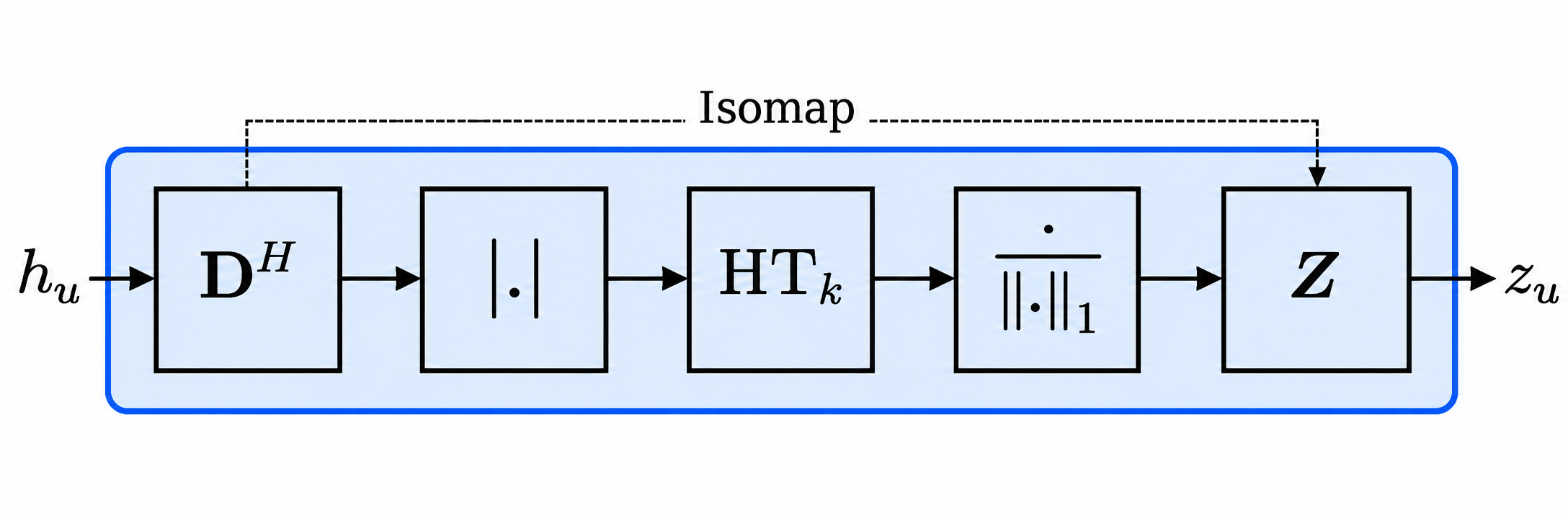}
    \caption{Model-based feedforward channel charting encoder.}
    \label{fig:model_based_encoder}
\end{figure}

We adopt the model-based feedforward encoder architecture
employed in \cite{10051826,10942729}, illustrated in
Fig.~\ref{fig:model_based_encoder}.
For an unseen channel observation $\mathbf h_u$,
the encoder computes its correlations with
each dictionary atom $\mathbf d_i$
and retains the $k$ largest
magnitudes through hard thresholding.
Denoting by $\mathcal T_u$ the indices of the
retained atoms, their normalized correlation
weights are given by 
\eqref{eq:norm_corr}:
\begin{equation}
    \eta_{u,i} =
    \frac{|\mathbf h_u^H\mathbf d_i|}
    {\sum_{j\in\mathcal T_u}
    |\mathbf h_u^H\mathbf d_j|},
    \quad i\in\mathcal T_u.
    \label{eq:norm_corr}
\end{equation}

These weights are then used to interpolate the
corresponding chart coordinates, yielding
\begin{equation}
    \mathbf z_u =
    \mathcal E_{\boldsymbol\theta}(\mathbf h_u)
    =
    \sum_{i\in\mathcal T_u}
    \eta_{u,i}
    \mathbf z_i.
\end{equation}
These operations are physically \textbf{interpretable},
as they rely on channel similarities and
chart-space interpolation.

To refine the ISOMAP-initialized encoder parameters,
we consider a dataset containing channel observations
and their associated timestamps.
We adopt the hybrid triplet network approach introduced
in \cite{9834035} (see Fig.~2 therein), which exploits
temporal relationships between observations through
triplet-based training.

Each triplet $(a,p,n)$ consists of an anchor sample $a$,
a positive sample $p$ acquired within a temporal window
$T_c$ along the same trajectory, and a negative sample
$n$ selected outside this window. The encoder is trained
by minimizing the triplet loss
\begin{equation}
    \mathcal L_{\mathrm{triplet}} =
    \frac{1}{|\mathcal S|}
    \sum_{(a,p,n)\in\mathcal S}
    \max\left(
    0,\,
    \|\mathbf z_a-\mathbf z_p\|_2
    -\|\mathbf z_a-\mathbf z_n\|_2
    +m
    \right),
    \label{eq:triplet_loss}
\end{equation}
where $\mathcal S$ denotes the set of training
triplets and $m$ is the margin.
Minimizing this loss brings temporally close
samples closer in the chart space while pushing
temporally distant samples farther apart, thereby
refining the initial ISOMAP chart.

To reduce the feedforward computational complexity
and the number of trainable parameters, we apply
the Similarity Subsampling algorithm described in
\cite{10942729} prior to triplet-based refinement.
Starting from the ISOMAP-initialized encoder parameters
$\mathbf D \in \mathbb C^{LNS\times N_c}$ and
$\mathbf Z \in \mathbb R^{N_c\times d}$,
the procedure consists of the following steps:

\begin{enumerate}
    \item \textbf{Similarity subsampling:}
    The algorithm selects $\widetilde N \ll N_c$
    representative calibration samples by reducing
    redundancy among their chart embeddings.

    \item \textbf{Reduced encoder construction:}
    The selected chart embeddings and their
    corresponding channel observations form
    the reduced matrices
    $\widetilde{\mathbf D}\in
    \mathbb C^{LNS\times\widetilde N}$ and
    $\widetilde{\mathbf Z}\in
    \mathbb R^{\widetilde N\times d}$.

    \item \textbf{Triplet-based refinement:}
    Finally, the reduced encoder parameters
    $\widetilde{\boldsymbol\theta}=
    \{\widetilde{\mathbf D},\widetilde{\mathbf Z}\}$
    are jointly optimized by minimizing the
    triplet loss.
\end{enumerate}

\begin{figure*}[t]
    \centering
    \includegraphics[width=\textwidth]
    {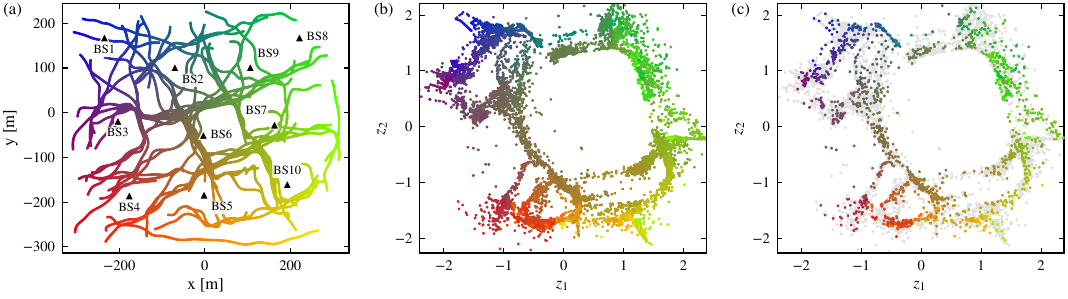}
    \caption{Calibration positions in physical space (a) and ISOMAP channel chart before (b) and after (c) Similarity Subsampling.}
    \label{fig:isomap_subsampling}
\end{figure*}

Fig.~\ref{fig:isomap_subsampling} illustrates
the effect of Similarity Subsampling, showing
that the overall structure of the initial ISOMAP
chart is preserved while retaining only
$\widetilde N=1500$ atoms out of $N_c = 9778$ observations.

The reduced encoder has the following
computational characteristics:

\begin{itemize}
    \item \textbf{Feedforward complexity:}
    Dominated by the calculation of the correlations between the input
    channel and the $\widetilde N$ retained dictionary
    atoms through \eqref{eq:norm_corr}, yielding
    $\mathcal C_{\mathrm{MB}}=
    \mathcal O(LNS\widetilde N)$.

    \item \textbf{Trainable parameters:}
    The matrices
    $\widetilde{\mathbf D}$ and
    $\widetilde{\mathbf Z}$ contain
    $N_{\mathrm{params}}=
    \widetilde N(2LNS+d)$
    trainable real-valued parameters.
\end{itemize}

Both quantities scale linearly with $\widetilde N$,
enabling the evaluation of the performance-complexity
trade-off by varying the number of retained samples. 

\subsection{MLP-Based Encoder}

For comparison, we consider an MLP-based encoder
\cite{9448128,11037113}, following the architecture
in Fig.~5 of \cite{9448128}. The input consists of
the concatenated real and imaginary parts of the
channel observation,
$\mathbf v_u=[\Re\{\mathbf h_u\}^T,
\Im\{\mathbf h_u\}^T]^T\in\mathbb R^{2LNS}$.
The network comprises six fully connected layers,
with batch normalization and ReLU activation
after each layer except the last. The width of
each successive hidden layer is halved, and the
output layer produces a $d$-dimensional chart
embedding.

The MLP is trained using the same triplet-based
framework, following Fig.~3 of \cite{9448128},
with three parameter-sharing encoders optimized
by minimizing the triplet loss in \eqref{eq:triplet_loss}.
Unlike the model-based encoder, the MLP relies
on generic learned transformations rather than
explicit channel-similarity operations, making
its mapping less physically interpretable.

To assess the trade-off between
\textbf{charting performance} and
\textbf{computational complexity}, we vary the
first-layer width $w$, which determines the
subsequent hidden-layer widths. The resulting
\textbf{feedforward complexity} is dominated by
the fully connected layers, yielding
$\mathcal C_{\mathrm{MLP}}=
\mathcal O(LNSw+w^2)$.

\section{Experimental Setup}

We evaluate the model-based encoder using MOCSID
\cite{11037113}, a ray-tracing dataset representing a realistic outdoor campus environment.
For a fair comparison with the published results,
we use the same training and testing trajectories
as in \cite{11037113}. The experimental parameters
are summarized in Table~\ref{tab:experimental_parameters}.

Channel preprocessing follows the delay-domain
truncation principle of \cite{10437714}, retaining
the first $C$ delay taps before reconstructing
the frequency-domain channels and selecting
$S$ central consecutive subcarriers.
Unlike \cite{10437714}, we preserve the complex-valued
channel coefficients without magnitude extraction
or Frobenius-norm normalization, yielding
$\widehat{\mathbf h}_u\in\mathbb C^{LNS}$.

Both encoders are trained using identical trajectory
splits and temporal triplet sampling.
To investigate the trade-off between charting
performance and training complexity, measured
by the number of trainable parameters, we vary
the number of retained atoms $\widetilde N$
for the model-based encoder and the first-layer
width $w$ for the MLP-based encoder.

Charting performance is evaluated on the pooled
test trajectories using trustworthiness (TW) and
continuity (CT) \cite{10.1007/3-540-44668-0_68}
to assess local neighborhood preservation,
and Kruskal stress (KS)
\cite{repec:spr:psycho:v:29:y:1964:i:1:p:1-27}
to assess global distance preservation.

\begin{table}[t]
\centering
\caption{Experimental Parameters}
\label{tab:experimental_parameters}
\renewcommand{\arraystretch}{1.05}
\begin{tabular*}{0.8\columnwidth}{@{\extracolsep{\fill}}l c@{}}
\hline
\textbf{Parameter} & \textbf{Value} \\
\hline
BSs, $L$ & $10$ \\
Antennas/BS, $N$ & $16$ \\
Carrier frequency, $f_c$ & $3.5$ GHz \\
Bandwidth & $15.36$ MHz \\
Original subcarriers, $W$ & $256$ \\
Retained delay taps, $C$ & $8$ \\
Selected subcarriers, $S$ & $8$ \\
Subcarrier spacing & $60$ kHz \\
Chart dimension, $d$ & $2$ \\
\hline
ISOMAP neighbors, $k_{\mathrm{NN}}$ & $25$ \\
Calibration samples, $N_c$ & $9778$ \\
Top-$k$ & $5$ \\
\hline
Triplet window, $T_c$ & $2$ s \\
Triplet margin, $m$ & $0.1$ \\
Epochs & $20$ \\
TW/CT neighbors & $5\%$ \\
\hline
Covariance snapshots, $T$ & $20LN$ \\
Subspace-energy threshold, $\alpha$ & $0.5$ \\
\hline
\end{tabular*}
\end{table}

\section{Performance and Computational Efficiency}

\begin{figure*}[t]
    \centering
    \includegraphics[width=\textwidth]
    {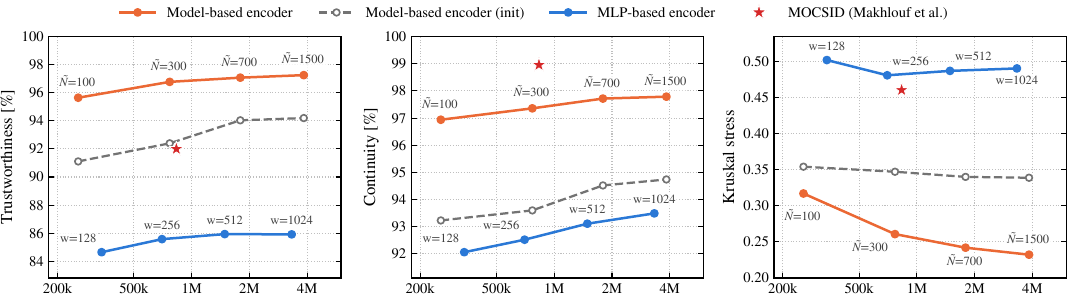}
    \caption{Channel charting performance versus
    the number of trainable parameters, evaluated
    using TW, CT, and KS.}
    \label{fig:perf_complexity_tradeoff}
\end{figure*}

Fig.~\ref{fig:perf_complexity_tradeoff} compares
TW, CT, and KS as functions of the number of
trainable parameters for the ISOMAP-initialized
and triplet-refined model-based encoders, alongside
the MLP baseline. The red star represents the
published MOCSID results \cite{11037113}.

The triplet-refined model-based encoder consistently
outperforms the trained MLP across the considered
parameter range, achieving higher TW and CT
and substantially lower KS. Notably, even the
ISOMAP-initialized encoder, without triplet
refinement, surpasses the trained MLP on all
three metrics, highlighting the effectiveness
of its initialization. Triplet refinement
further enhances chart quality, while increasing
$\widetilde N$ leads to diminishing performance
gains.

Compared with the published MOCSID results
\cite{11037113}, the triplet-refined model-based
encoder achieves higher TW and lower KS, while
maintaining slightly lower CT. Overall, these
results demonstrate a more favorable trade-off
between charting performance and the number
of trainable parameters for the model-based
architecture.

\begin{figure}[t]
    \centering
    \includegraphics[width=\columnwidth]
    {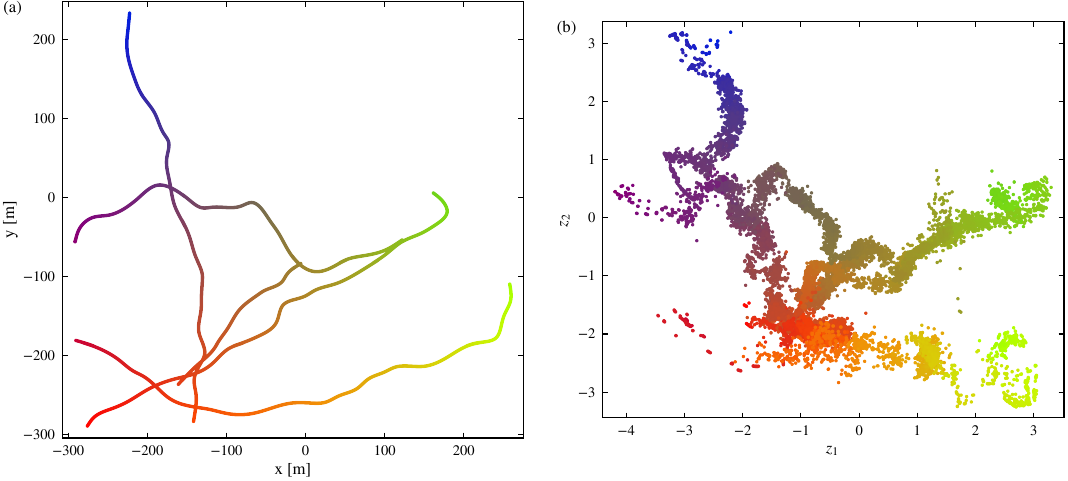}
    \caption{Physical space (a) and channel chart (b) of the pooled test trajectories.}
    \label{fig:pooled_test_chart}
\end{figure}

To illustrate the resulting spatial representation,
Fig.~\ref{fig:pooled_test_chart} presents the
channel chart obtained by the trained model-based
encoder with $\widetilde N=1500$ retained atoms
on the pooled test trajectories, achieving
TW = 97.22\%, CT = 97.91\%, and KS = 0.2181. 

Remarkably, the low KS value reflects the faithful
preservation of the global spatial structure and
fine details of the individual trajectories.

\section{Versatility Across Channel Representations}
\label{sec:versatility}

The versatility of the model-based encoder lies in
its ability to reuse the trained parameters
$\widetilde{\boldsymbol\theta}=
\{\widetilde{\mathbf D},\widetilde{\mathbf Z}\}$
across different channel representations without
retraining. While conventional channel charting
relies on instantaneous CSI, such information
may be unavailable in certain applications.

For instance, in jammer suppression
\cite{Sawadogo2026Jamming}, the instantaneous
CSI of malicious transmitters may be unavailable,
whereas the received interference covariance
matrix can be estimated and exploited.

To demonstrate this versatility, we consider the
jammer scenario introduced in the system model,
using the trained model-based encoder with
$\widetilde N=1500$ retained atoms.
In practice, the interference covariance matrix
is empirically estimated from a finite number
of observations by averaging over $T$ snapshots
and $S$ subcarriers as
\begin{equation}
    \widehat{\mathbf R}_e
    =
    \frac{1}{ST}
    \sum_{t=1}^{T}\sum_{s=1}^{S}
    \mathbf y_{s,t}\mathbf y_{s,t}^H
    \in\mathbb C^{LN\times LN}.
\end{equation}

\begin{algorithm}[t]
\caption{Covariance-to-Chart Feedforward Processing}
\label{alg:covariance_chart}
\begin{algorithmic}[1]
\Require $\widehat{\mathbf R}_e$,
$\widetilde{\boldsymbol\theta}
=\{\widetilde{\mathbf D},\widetilde{\mathbf Z}\}$,
$K_e$, $\alpha$

\State Eigendecompose
$\widehat{\mathbf R}_e
=\mathbf U\boldsymbol\Lambda\mathbf U^H$
\State Retain the $r=K_e$ dominant eigenvectors:
$\mathbf U_{\mathrm{sig}}=
[\mathbf u_1,\ldots,\mathbf u_r]
\in\mathbb C^{LN\times r}$

\For{$i=1,\ldots,\widetilde N$}
    \State Partition $\widetilde{\mathbf d}_i$
    into $\{\widetilde{\mathbf d}_{i,s}\in
    \mathbb C^{LN}\}_{s=1}^{S}$
    \State Compute
    $\rho_i=\sum_{s=1}^{S}
    \|\mathbf U_{\mathrm{sig}}^H\widetilde{\mathbf d}_{i,s}\|_2^2$
\EndFor

\State Select candidate atoms:
$\mathcal I=
\{i:\rho_i\geq\alpha\max_j\rho_j\}$

\State Apply weighted $K_e$-means to
$\{\widetilde{\mathbf z}_i\}_{i\in\mathcal I}$
with weights $\{\rho_i\}_{i\in\mathcal I}$

\Statex \textbf{Output:} $K_e$ centroids
$\{\mathbf z_k^{\mathrm{Cov}}\}_{k=1}^{K_e}$
as jammer chart locations.
\end{algorithmic}
\end{algorithm}

Algorithm~\ref{alg:covariance_chart} describes
the covariance-to-chart feedforward processing,
assuming that the number of jammers $K_e$ is known.
Unlike the approach in \cite{Sawadogo2026Jamming},
which associates each jammer with a dominant
covariance eigenmode, our method exploits the
retained interference subspace without assigning
individual eigenvectors to specific jammers.
Specifically, the $K_e$ dominant eigenvectors
of the estimated covariance matrix are retained
to approximate the interference subspace
$\mathbf U_{\mathrm{sig}}$.
Each dictionary atom is then partitioned
across subcarriers, and its alignment with
this subspace is quantified by $\rho_i$.

Atoms satisfying
$\rho_i\geq\alpha\max_j\rho_j$ $(0\leq\alpha\leq 1)$
are selected as candidate atoms, indicating strong
alignment with the retained interference subspace. Their corresponding
chart coordinates $\widetilde{\mathbf z}_i$ are
subsequently clustered using weighted $K_e$-means,
with $\rho_i$ as weights. The resulting centroids
$\mathbf z_k^{\mathrm{Cov}}$ provide the jammer
locations in the channel chart.

To assess whether the subspace energies $\rho_i$
reflect meaningful spatial information not only
in the channel chart but also in physical space,
we consider a simple nearest-neighbor-based
localization approach.
The calibration positions $\mathbf p_i$ of the
dictionary atoms are weighted by their subspace
energies $\rho_i$ within each covariance-based
cluster $\mathcal C_k$, where $\mathcal C_k$
denotes the indices assigned to cluster $k$
by weighted $K_e$-means, yielding
\begin{equation}
    \widehat{\mathbf p}_k^{\mathrm{Cov}}
    =
    \frac{\sum_{i\in\mathcal C_k}
    \rho_i\mathbf p_i}
    {\sum_{i\in\mathcal C_k}\rho_i}.
\end{equation}

For benchmarking, we consider an oracle baseline
assuming perfect knowledge of the jammers'
instantaneous CSI at the BSs, providing a reference
to assess covariance-based localization accuracy.
The CSI-based position estimates use the same
top-$k$ atoms and normalized correlation weights
as the encoder, defined in
\eqref{eq:norm_corr}:
\begin{equation}
    \widehat{\mathbf p}_k^{\mathrm{CSI}}
    =
    \sum_{i\in\mathcal T_k}
    \eta_{k,i}\mathbf p_i.
\end{equation}

To quantitatively evaluate localization accuracy,
we compute the mean localization error (MLE)
over the $K_e$ jammers for both covariance-based
and CSI-based estimates, defined as

\begin{equation}
    \mathrm{MLE}^{(q)}
    =
    \frac{1}{K_e}
    \sum_{k=1}^{K_e}
    \left\|
    \widehat{\mathbf p}_k^{(q)}
    -\mathbf p_k
    \right\|_2,
    \quad
    q\in\{\mathrm{Cov},\mathrm{CSI}\},
    \label{eq:localization_error}
\end{equation}

where $\mathbf p_k$ denotes the ground-truth
position of jammer $k$. The MLE is expressed
in meters.

\begin{figure*}[t]
    \centering
    \includegraphics[width=\textwidth]
    {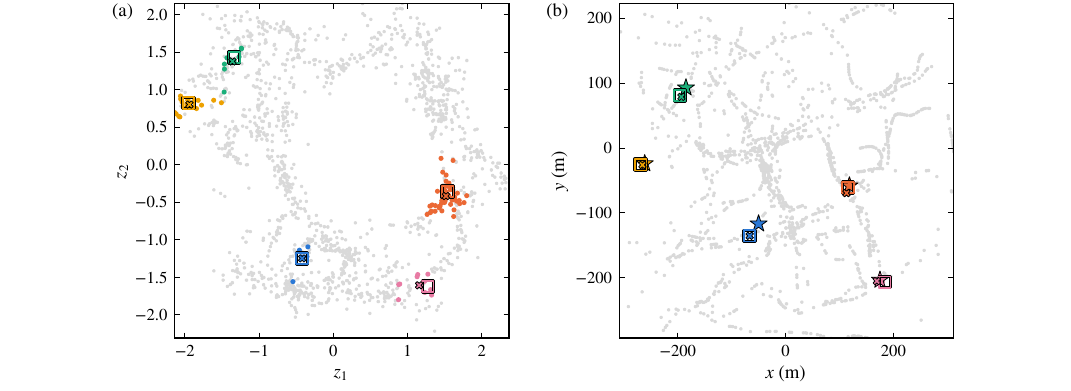}
    \caption{Localization of five simultaneous jammers
    (one color per jammer).
    (a) Channel chart: colored dots denote selected atoms;
    $\boldsymbol{\times}$ Covariance-based chart points
    $\mathbf z_k^{\mathrm{Cov}}$;
    $\square$ CSI-based chart points
    $\mathbf z_k^{\mathrm{CSI}}$.
    (b) Physical space:
    $\boldsymbol{\times}$ Covariance-based estimates
    $\widehat{\mathbf p}_k^{\mathrm{Cov}}$;
    $\square$ CSI-based estimates
    $\widehat{\mathbf p}_k^{\mathrm{CSI}}$;
    $\star$ Ground-truth positions $\mathbf p_k$.}
    \label{fig:jammer_localization}
\end{figure*}

\begin{figure}[t]
    \centering
    \includegraphics[width=\columnwidth]
    {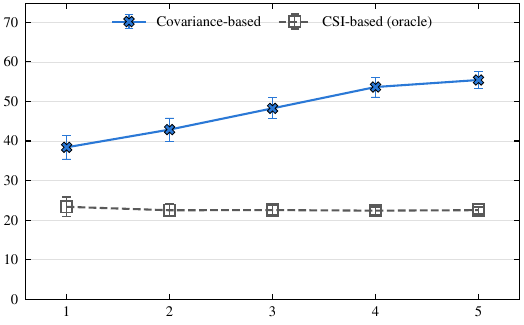}
    \caption{
    Mean localization error versus $K_e$.}
    \label{fig:localization_vs_k}
\end{figure}

As shown in Fig.~\ref{fig:jammer_localization},
the covariance-based chart points are generally
close to their CSI-based counterparts, while the
corresponding physical position estimates remain
reasonably close to the ground truth.
These observations indicate that the subspace
energies $\rho_i$ capture meaningful spatial
information in both the channel chart and
physical space, even in the absence of
instantaneous jammer CSI.

Fig.~\ref{fig:localization_vs_k} reports the MLE
defined in \eqref{eq:localization_error} for both
covariance-based and CSI-based localization,
averaged over 500 Monte Carlo realizations with
randomly sampled jammer positions along distinct
test trajectories.
Recall that the dataset covers a physical area of
$625\,\mathrm{m}\times535\,\mathrm{m}$.
The CSI-based oracle baseline remains nearly
constant as $K_e$ increases, since each jammer
is localized independently using its own
instantaneous CSI. In contrast, the covariance-based
MLE increases with $K_e$, as the superposition
of multiple jammer contributions makes their
separation within the interference subspace
more challenging.

It should be emphasized that the objective of this
study is not to optimize jammer localization accuracy,
but rather to demonstrate the versatility of the
trained model-based encoder across different channel
representations. Covariance-based jammer localization
serves as an illustrative application of this capability,
highlighting the potential of the proposed architecture
to support diverse wireless communication tasks beyond
conventional channel charting.

\section{Conclusion}

This paper investigated a model-based feedforward
architecture for efficient, interpretable, and
versatile channel charting, combining ISOMAP-based
initialization exploiting spatial channel similarities
with triplet-based refinement leveraging temporal
relationships.
Numerical results demonstrated superior charting
quality with fewer trainable parameters than
conventional MLP-based encoders, achieving improved
neighborhood preservation and global distance
consistency. The architecture further provides
inherent interpretability through physically meaningful
channel-similarity operations and chart-space
interpolation.

Its versatility was demonstrated through
covariance-based localization of multiple simultaneous
jammers, illustrating the ability to exploit different
channel representations using the same trained
encoder parameters.
Although localization accuracy decreases as the
number of simultaneous jammers increases, the
proposed approach enables their localization without
requiring instantaneous jammer CSI.

These findings highlight the potential of model-based
feedforward channel charting for a broad range of
wireless communication applications.

Future work will investigate localization with an
unknown number of jammers and assess the impact
of similarity-based dictionary subsampling on
localization accuracy.

\bibliographystyle{IEEEtran}
\bibliography{References}
\end{document}